\documentclass[11pt]{article}
\usepackage[T1]{fontenc}
\usepackage[utf8]{inputenc}
\usepackage{lmodern}
\usepackage[margin=1in]{geometry}
\usepackage{amsmath}
\usepackage{booktabs}
\usepackage{graphicx}
\usepackage[round]{natbib}
\usepackage[hidelinks]{hyperref}
\usepackage{xurl}

\newcommand{\m}[1]{\texttt{#1}}

\title{When Structure Hurts and Meaning Helps:\\Auditing the Gemma 4 Code Graph for Bug Localization}
\author{Ayesha Shahzad\\MASSH AI Services, London, UK\\\texttt{admin@masshai.com}}
\date{}

\begin{document}
\maketitle

\begin{abstract}
The Gemma 4 Developer Agent competition \citep{markowitz2026} ships a code graph and 256-dimensional node embeddings for every task, together with three agent tools built on them. We ask: do these structures help find the functions a fix has to edit? On the 129 public tasks (117 with function-level labels), we compare nine localization methods that need no LLM calls: keyword search, issue-derived seeds, the released call graph, the released embeddings, and Personalized PageRank (PPR) over the released graph and over a richer AST graph we build. Keyword search over code identifiers puts a gold function in the top 5 for 48.7\% of tasks. Every fixed PPR variant is worse, at 31.6\% to 36.8\% (paired exact test, $p \le 0.003$ in every comparison), even with richer edge types. 47\% of tasks are written in plain language, and there the best structural or lexical method reaches only 29.1\%. Across all 127 released graphs, connected nodes have near-identical embeddings (mean cosine 0.988) while vector similarity is uncorrelated with code text ($r = 0.03$), and the similarity tool cannot accept free text. In contrast, embedding the issue text with an off-the-shelf model (EmbeddingGemma-300m) puts a gold file in the top 10 for 96.6\% of tasks (keyword search: 83.8\%; $p = 0.0001$), and fusing it with keyword search puts a gold function in the top 10 for 71.8\% (keyword search: 54.7\%; $p < 0.0001$). Adding graph diffusion as an extra vote lowers this to 62.4\% ($p = 0.001$). The bottleneck for small local agents on these tasks is semantic matching of plain-language issues, not graph navigation.
\end{abstract}

\section{Introduction}
The competition asks participants to post-train Gemma 4 31B into an agent that fixes real bugs offline, with a 12-hour budget for about 120 hidden tasks: roughly 6 minutes per task. Localization (finding which code to edit) is expensive in that budget: every navigation step costs a model turn and every graph tool call is debited from the tool-call budget. The released graph tools (\m{get\_code\_neighbors}, \m{get\_code\_subgraph}, \m{search\_similar\_code}) exist to make it cheaper.

Public entries report that keyword search beats the released tools \citep{aghasalim2026} and that anchored PPR with gated LLM navigation reaches Recall@5 around 0.3 \citep{satiricalguru2026}. We contribute:
\begin{enumerate}
\item A controlled comparison of nine LLM-free localizers on one label set and one candidate set, including PPR over a richer AST graph, separating ``the released graph is too sparse'' from ``fixed diffusion is the wrong tool''.
\item A breakdown by issue style, identifying plain-language issues as the dominant failure mode.
\item An audit of the released graph and embeddings.
\item A positive result: dense retrieval with the issue text as the query is complementary to keyword search, and their fusion gives a significantly better shortlist, with no training and no LLM calls.
\end{enumerate}

\section{Data and Labels}
\paragraph{Tasks.} The public split has 129 tasks from four repositories: fastapi (67), rich (48), requests (13) and httpx (1). Each has a base commit, a problem statement, a reference patch and tests.

\paragraph{Repository view.} For each task we clone the upstream repository at the base commit and parse every Python file with the \m{ast} module, excluding tests, docs, \m{docs\_src}, examples, benchmarks and scripts. Definitions are named by their dotted module path as Python resolves packages, which reproduces the released graph's node ids (e.g.\ \m{src/requests/models.py} becomes \m{requests.models}).

\paragraph{Gold labels.} Gold files are the existing \m{.py} files the reference patch modifies. Gold functions are the innermost definitions, at the base commit, containing a removed or modified line; inserted lines count only if the lines on both sides of the insertion lie in the same definition, so a new top-level function does not mislabel its neighbour. 117 of 129 tasks have at least one gold function (473 in total); the other 12 only add new files, edit module-level code or touch excluded paths.

\section{Methods Compared}
All methods rank the same candidate set: non-test definitions of the repository. None of them calls an LLM (Table~\ref{tab:methods}).

\begin{table}[h]
\centering\small
\begin{tabular}{@{}lp{0.72\linewidth}@{}}
\toprule
Method & Description \\
\midrule
\m{bm25} & BM25 \citep{robertson2009} over each definition's code view: name, identifiers, argument names, string literals of at most 80 characters, first docstring line \\
\m{seed\_only} & Weighted issue signals (traceback frames, file paths, dotted names, identifiers matching at most 5 definitions) plus a BM25 prior \\
\m{released\_1hop} & Seeds plus their neighbours in the released call graph, mimicking \m{get\_code\_neighbors} \\
\m{emb\_centroid} & Cosine similarity to the centroid of the seed nodes' released embeddings \\
\m{ppr\_released} & PPR (\citealp{page1999,haveliwala2002}; damping $\alpha = 0.5$, degree normalization $\beta = 0.5$) seeded by \m{seed\_only}, over the released call graph \\
\m{ppr\_ast (calls only)} & PPR over our AST graph with contains, imports and calls edges \\
\m{ppr\_ast} & Adds references edges (a symbol used but not called, e.g.\ in \m{isinstance}) and inheritance edges \\
\m{ppr\_ast+released} & \m{ppr\_ast} plus the released call edges \\
\m{ppr\_full} & \m{ppr\_ast+released} plus $k$-nearest-neighbour edges from the released embeddings ($k = 5$, cosine $\ge 0.5$, near-duplicate vectors skipped) \\
\bottomrule
\end{tabular}
\caption{The nine LLM-free localization methods.}
\label{tab:methods}
\end{table}

The code view drops long string literals because FastAPI's long \m{Doc("...")} parameter strings otherwise make functions such as \m{FastAPI.\_\_init\_\_} match almost every issue. Edge weights (contains 1.0, calls 0.5, inherits 0.5, references 0.3, imports 0.3, embedding kNN 0.3), $\alpha$ and $\beta$ were fixed in advance and not tuned.

\paragraph{Metrics.} Func@$k$ is the share of tasks with at least one gold function in the top $k$. Func R@10 is the fraction of gold functions in the top 10. File@$k$ is the share of tasks with at least one gold file among the first $k$ distinct files in the ranking.

\section{Results}
\subsection{Main comparison}

\begin{table}[h]
\centering\small
\begin{tabular}{@{}lrrrrrr@{}}
\toprule
Method & Func@1 & Func@5 & Func@10 & Func R@10 & File@1 & File@5 \\
\midrule
\m{bm25} (code view) & 19.7 & 48.7 & 53.8 & 41.0 & 35.7 & 69.0 \\
\m{seed\_only} & 24.8 & 49.6 & 57.3 & 43.1 & 40.3 & 70.5 \\
\m{released\_1hop} & 17.9 & 47.9 & 56.4 & 43.2 & 42.6 & 69.8 \\
\m{emb\_centroid} & 0.0 & 5.1 & 7.7 & 3.7 & 17.1 & 59.7 \\
\m{ppr\_released} & 17.9 & 36.8 & 41.9 & 29.3 & 34.9 & 65.1 \\
\m{ppr\_ast (calls only)} & 16.2 & 32.5 & 47.0 & 33.1 & 32.6 & 65.1 \\
\m{ppr\_ast} & 19.7 & 32.5 & 46.2 & 33.9 & 36.4 & 64.3 \\
\m{ppr\_ast+released} & 17.9 & 31.6 & 45.3 & 32.4 & 33.3 & 62.8 \\
\m{ppr\_full} (+emb kNN) & 14.5 & 35.0 & 47.9 & 34.4 & 28.7 & 65.9 \\
\bottomrule
\end{tabular}
\caption{Localization on the 117 public tasks with function labels (percent).}
\label{tab:main}
\end{table}

\paragraph{Finding 1: lexical signals are the strongest of the nine baselines,} putting a gold function in the top 5 for about half of all tasks and a gold file for about 70\% (Table~\ref{tab:main}).

\paragraph{Finding 2: one hop of the released graph is roughly neutral,} within 2 points of \m{seed\_only} at Func@5, Func@10 and Func R@10, though 6.9 points lower at Func@1.

\paragraph{Finding 3: fixed multi-hop diffusion consistently hurts.} All five PPR variants lose 13 to 18 points of Func@5 against \m{seed\_only}, on the sparse released graph and on our richer AST graph alike. Adding reference and inheritance edges leaves Func@5 unchanged (32.5). Fixed propagation moves probability mass from correct, directly matched seeds towards well-connected neighbours.

\paragraph{Finding 4: diffusion is not entirely redundant.} \m{ppr\_full} finds a gold function in the top 5 for 4 tasks \m{bm25} misses (while losing 20). A per-task oracle over the two would reach 52.1\% Func@5, and over all nine methods 56.4\%: the headroom for a method that decides when to propagate.

\paragraph{Statistical check.} On paired per-task outcomes (exact McNemar test), every PPR variant is significantly worse than \m{seed\_only} ($p \le 0.001$; e.g.\ 21 tasks solved only by \m{seed\_only}, 1 only by \m{ppr\_ast}) and than \m{bm25} ($p \le 0.003$); \m{released\_1hop} is indistinguishable from both. A paired bootstrap (2,000 resamples) gives a 95\% interval of 7.7 to 21.4 points for the \m{seed\_only} minus \m{ppr\_full} gap; for \m{bm25} alone, the interval is 40.2\% to 57.3\%.

\subsection{Where does each signal help?}

\begin{table}[h]
\centering\small
\resizebox{\linewidth}{!}{%
\begin{tabular}{@{}lrrrrrrrr@{}}
\toprule
Issue style & $n$ & \m{bm25} & \m{seed\_only} & \m{released\_1hop} & \m{ppr\_released} & \m{ppr\_ast} & \m{ppr\_full} & \m{emb\_centroid} \\
\midrule
Traceback & 1 & 100 & 100 & 100 & 100 & 100 & 100 & 0 \\
File path, no traceback & 8 & 62.5 & 50.0 & 62.5 & 50.0 & 50.0 & 50.0 & 12.5 \\
Identifiers only & 53 & 66.0 & 69.8 & 67.9 & 56.6 & 47.2 & 52.8 & 7.5 \\
Plain language & 55 & 29.1 & 29.1 & 25.5 & 14.5 & 14.5 & 14.5 & 1.8 \\
\bottomrule
\end{tabular}}
\caption{Func@5 by issue style (percent; the groups are mutually exclusive).}
\label{tab:style}
\end{table}

\paragraph{Finding 5: plain-language issues are the bottleneck.} 47\% of tasks contain no traceback, file path or identifier that matches a definition, and every method in Table~\ref{tab:main} reaches at most 29.1\% on them (Table~\ref{tab:style}). PPR halves performance on this group (14.5\%), because its seeds then come almost only from the weak BM25 prior.

\paragraph{Finding 6: the setting graph methods were designed for is almost absent.} Graph-guided localization is usually motivated by stack traces, where the fix sits a hop or two from the failing frame. Only 1 of 117 public tasks contains a traceback that points into the repository.

The ranking is stable across repositories. On fastapi ($n = 61$), \m{bm25}, \m{seed\_only} and \m{released\_1hop} all reach 52.5\% Func@5 and the PPR variants 29.5\% to 36.1\%. On rich ($n = 44$), the lexical methods reach 38.6\% and the PPR variants 25.0\% to 34.1\%.

\subsection{Embedding the issue text}
We embed the issue and every candidate definition with EmbeddingGemma-300m \citep{embeddinggemma2025}, off the shelf: query ``\m{task: code retrieval | query: [issue]}'' (6,000 characters), document ``\m{title: [id] | text: [code]}'' (3,000 characters). \m{dense} ranks by cosine similarity; fusions use equal-weight reciprocal rank fusion (\citealp{cormack2009}; $k = 60$, untuned). Table~\ref{tab:dense} comes from one run over the AST candidate set, so \m{bm25} differs slightly from Table~\ref{tab:main}, which also includes released-graph-only nodes. All $p$-values below are paired exact tests.

\begin{table}[h]
\centering\small
\begin{tabular}{@{}lrrrrr@{}}
\toprule
Method & Func@1 & Func@5 & Func@10 & File@5 & File@10 \\
\midrule
\m{bm25} & 19.7 & 48.7 & 54.7 & 72.6 & 83.8 \\
\m{seed} & 23.9 & 49.6 & 58.1 & 74.4 & 82.1 \\
\m{ppr} & 18.8 & 33.3 & 45.3 & 66.7 & 83.8 \\
\m{dense} & 23.1 & 53.8 & 59.8 & 85.5 & 96.6 \\
\m{bm25} + \m{dense} & 30.8 & 55.6 & 71.8 & 85.5 & 93.2 \\
\m{seed} + \m{dense} & 29.1 & 55.6 & 59.8 & 79.5 & 88.9 \\
\m{bm25} + \m{dense} + \m{seed} & 30.8 & 56.4 & 61.5 & 76.9 & 88.0 \\
\m{bm25} + \m{dense} + \m{ppr} & 28.2 & 54.7 & 62.4 & 77.8 & 87.2 \\
all four & 29.1 & 55.6 & 61.5 & 75.2 & 87.2 \\
\bottomrule
\end{tabular}
\caption{Single signals and fusions on the 117 labelled tasks (percent).}
\label{tab:dense}
\end{table}

\paragraph{Finding 7: the issue embedding finds the right file.} \m{dense} puts a gold file in the top 10 for 96.6\% of tasks, against 83.8\% for \m{bm25} (15 tasks gained, 0 lost; $p = 0.0001$). At function level, \m{dense} alone is not significantly better than \m{bm25} (Func@5 +5.1 points, $p = 0.44$). An earlier identical run gave 55.6\%, reflecting run-to-run variation of bf16 GPU inference.

\paragraph{Finding 8: keyword search plus the issue embedding is the best shortlist.} Their fusion raises Func@10 to 71.8\%, against 54.7\% for \m{bm25} (22 tasks gained, 2 lost; $p < 0.0001$; 95\% interval 9.4 to 24.8 points), 58.1\% for \m{seed} ($p = 0.0009$) and 59.8\% for \m{dense} ($p = 0.013$). It also raises Func@1 from 19.7\% to 30.8\% ($p = 0.015$) and, on plain-language issues, Func@10 from 34.5\% to 54.5\% ($p = 0.003$).

\paragraph{Finding 9: graph diffusion does not help even as a vote.} Adding \m{ppr} to the fusion lowers Func@10 from 71.8\% to 62.4\% (11 tasks lost, 0 gained; $p = 0.001$), and on plain-language issues it loses 8 tasks and gains none ($p = 0.008$). Adding \m{seed} instead causes a similar drop (61.5\%, $p = 0.004$), so part of the loss reflects equal-weight fusion diluting the two strongest signals. Either way, no tested combination benefits from the graph.

\section{Audit of the Released Graph and Embeddings}
Counts are summed over the 129 tasks (some tasks share a base commit).
\begin{itemize}
\item \textbf{Label coverage.} 424 of 473 gold functions (89.6\%) exist as released graph nodes; graph tools alone cannot reach the rest.
\item \textbf{Edge types.} The only edge type is \m{calls} (460,018 edges). The harness documentation mentions \m{DEFINED\_IN} and \m{IMPORTS} filters, but no such edges exist in the data.
\item \textbf{Async functions.} An earlier public report found none; now 2,114 of 2,839 async definitions (74.5\%) are present.
\item \textbf{Docs and tests.} Released ids drop non-package prefixes (\m{docs\_src/...} becomes a top-level module), so examples and tests look like ordinary symbols.
\item \textbf{Duplicate embeddings.} 214,177 of 370,683 vectors (57.8\%) have a near-identical twin (cosine $\ge 0.9999$), and 58,112 (15.7\%) are exact redundant copies.
\item \textbf{What the embeddings encode.} Across all 127 graphs, connected pairs have mean cosine 0.988 (0.985 to 0.991 in every graph) against 0.83 for random pairs, and vector similarity is essentially uncorrelated with code-text overlap (mean $r = 0.03$, range $-0.09$ to $0.11$). The vectors behave like graph-smoothed features that say little about what the code does, matching their 59.7\% file-level but 5.1\% function-level Hit@5. Isolated nodes and exact duplicates are mostly a fastapi effect (69\% of its nodes have no edges, many of them documentation examples; 3\% to 8\% elsewhere). They are also not EmbeddingGemma-300m vectors: across five input formats on 40 nodes of one graph, mean cosine with the released vectors was 0.003 to 0.032.
\item \textbf{No free-text queries.} Per the harness README, \m{search\_similar\_code} resolves the query against node names, so it cannot use an issue description.
\end{itemize}

\section{Limitations and Threats to Validity}
\begin{itemize}
\item \textbf{Small, skewed test set.} 117 labelled tasks, 90\% from fastapi and rich; the file-path (8) and traceback (1) rows are anecdotal.
\item \textbf{Decisions made after inspection.} After inspecting the first 3 tasks we added the BM25 code view and the reference and inheritance edges. Nothing was tuned on the full set.
\item \textbf{Localization only.} We do not measure resolve rate.
\item \textbf{One setting each.} One PPR setting, and one dense model, prompt and fusion rule, all untuned; call and reference edges are resolved by name only.
\item \textbf{Deployment.} Using dense retrieval in the offline harness means shipping the model (about 1.2\,GB) and embedding definitions at run time; we have not measured that cost.
\end{itemize}

\section{Related Work}
SWE-bench \citep{jimenez2024} established repository-level issue resolution; Agentless \citep{xia2024} showed that a fixed localize-then-repair pipeline competes with free-form agents. LocAgent \citep{chen2025}, CoSIL \citep{cosil2025} and RepoGraph \citep{ouyang2025} use code graphs to guide LLM agents. SweRank \citep{swerank2025} and CoRet \citep{coret2025} learn dense retrievers for localization, consistent with our dense result. PPR \citep{page1999,haveliwala2002} and HippoRAG \citep{gutierrez2024} motivate our diffusion baselines. Within this competition, \citet{aghasalim2026}, \citet{satiricalguru2026} and \citet{benadict2026} published related analyses.

\section{Conclusion and Next Steps}
On the public tasks, the released graph and embeddings do not improve LLM-free localization, and fixed graph diffusion significantly hurts it, even on a richer AST graph. The real gap is semantic: almost half the issues are plain language. Embedding the issue with a small off-the-shelf model finds a gold file in the top 10 for 96.6\% of tasks, and fusing it with keyword search yields a 10-item shortlist containing a gold function for 71.8\%. Graph diffusion lowers quality whether it replaces or joins the other signals. Two directions follow: shipping issue-text retrieval to agents, and learning when, if ever, propagation should add to it.

\section*{Reproducibility}
Sections 4.1, 4.2 and the label and graph counts in Section 5 come from one Python script (\m{graphloc.py}, using \m{ast}, \m{rank\_bm25}, \m{unidiff}, \m{networkx} and \m{numpy}) run on a CPU with no LLM; it writes one JSON line per task with labels, metrics and top-10 rankings. Section 4.3 and the embedding probes in Section 5 come from short notebook cells, using EmbeddingGemma-300m on one L4 GPU (about 30 minutes for all tasks). Code: \url{https://www.kaggle.com/code/ashshaz/gemma-4-code-graph-localization-audit}.

\end{document}